# Reduce-Forward: A Semantic Switching Architecture for the Internet of Agents

Wai-xi Liu, Member, IEEE, Jun Cai, Kong-yang Chen, Wen-Li Shang, Qing-Chun Chen

***Abstract—***The rapid adoption of intelligent agents is making the Internet of Agents (IoA) a natural next stage in the evolution of the Internet. Aiming to help agent collaboration, IoA shows completely new characteristics that are totally different from the existing Internet. These pose a fundamental challenge for conventional packet switching architecture, which devoted itself to deliver bits correctly (correct syntactic). Thus, we propose a semantic switching architecture based on the Reduce-Forward principle. Aiming to maximize task effectiveness, as a task progresses, semantic switching enables the network to jointly determine what information is worth generating, which computations are worth performing, and what data are worth transmitting, while allowing downstream network nodes to independently verify these decisions against the original acceptance condition. Finally, we show some new research opportunities for networks based on the semantic switching architecture.

## I. Introduction

Advances in artificial intelligence, particularly in large language models, have given rise to agents that can observe their environment, plan a course of action, invoke tools, and enlist other agents to carry out a task. Gartner projects that by 2028, agentic AI will make at least 15% of day-to-day work decisions autonomously and will be part of 33% of enterprise software applications. An agent may be a digital worker, a robot, or a service that exposes its capabilities through an application programming interface. Alongside people and connected devices, agents thus become network participants that can initiate exchanges and select collaborators. This shift from human-computer interaction to agent-to-agent communication raises an interoperability problem. Multi-agent system was designed around agents from a single ecosystem, ran on a single device, or prescribed communication paths in advance [1]. Those assumptions make it difficult to recruit a third-party agent across a network and revise its role as a task unfolds.

So, the traditional Internet centered on information delivery will move towards an Internet of agents (IoA) focused on assisting agent collaboration to complete tasks [1], [2], [3], marking a new turning point in Internet development. In IoA, agents exchange environmental observations, model outputs, and control messages to maintain shared state and reach joint decisions. IoA not only handles data delivery between agents, but also needs to support state sharing and joint decision-making among multiple agents. Every transmission in the network not only affects data delivery but also directly impacts task execution results. So, the future Internet must have the ability to understand tasks, schedule based on semantics, and coordinate resources.

Fig. 1. shows an illustrative example of cross-domain agent interactions in IoA. Consider two agents operating in distinct domains, e.g., domains 1 and 4. Initially, each agent registers with a proxy agent hosted on its respective domain gateway to facilitate agent discovery. Gateway proxy agents then broadcast the capabilities of all registered agents within their domain. Upon identifying a common task, the two agents initiate collaboration, facilitated by relay gateways that manage inter-domain communication. Throughout the interaction, gateway proxy agents coordinate and synchronize the agents’ states, ensuring consistency and coherence across domains.

The emergence of IoA marks both an expansion in network scale and a more fundamental shift in how networks are designed, how resources are organized, and how information is processed. IoA show lots of distinctive characteristics that are totally different from the existing Internet, including like, “**Massive, smart, and dynamic communication terminals**”, “**Different requirement, multi-semantic, multi-modal traffic patterns**”, “**Tight Coupling, multi-dimensional heterogeneous resources**”, and “**Task effectiveness driven network design goals**”. These characteristics expose some challenges for the existing packet switching networks that follow a 'layered decoupling' architecture and a 'best-effort' packet delivery: “**Value-blind switching decisions**”.

IoA, cross-domain agent collaboration, need a common mechanism so that the receiving node can check what's still missing in a task and only continue communicating for those unmet conditions. Thus, this article proposes semantic switching architecture, with the *Reduce-Forward* principle. The proposed architecture holds three distinguishing properties. (*i*) **Coupled evolution of semantic information and communication requirements**. Computation reshapes communication requirements, which in turn determine what the network computes, what it communicates, and with whom. (*ii*) **Unified acceptance criterion for computation and communication**, enabling network nodes to determine whether a prospective computation or communication remains necessary under the same acceptance semantics. (*iii*) **Cross-domain verifiability of residual requests**, enabling different administrative domains to make and independently verify these decisions under shared acceptance semantics, even when they employ different computational models and execution strategies.

Wai-xi Liu, Kong-yang Chen, Wen-Li Shang, and Qing-Chun Chen is with Guangzhou University, Guangzhou, P. R. China.
Wai-xi Liu is with State Key Laboratory of Internet Architecture, Tsinghua University, Beijing, P. R. China.

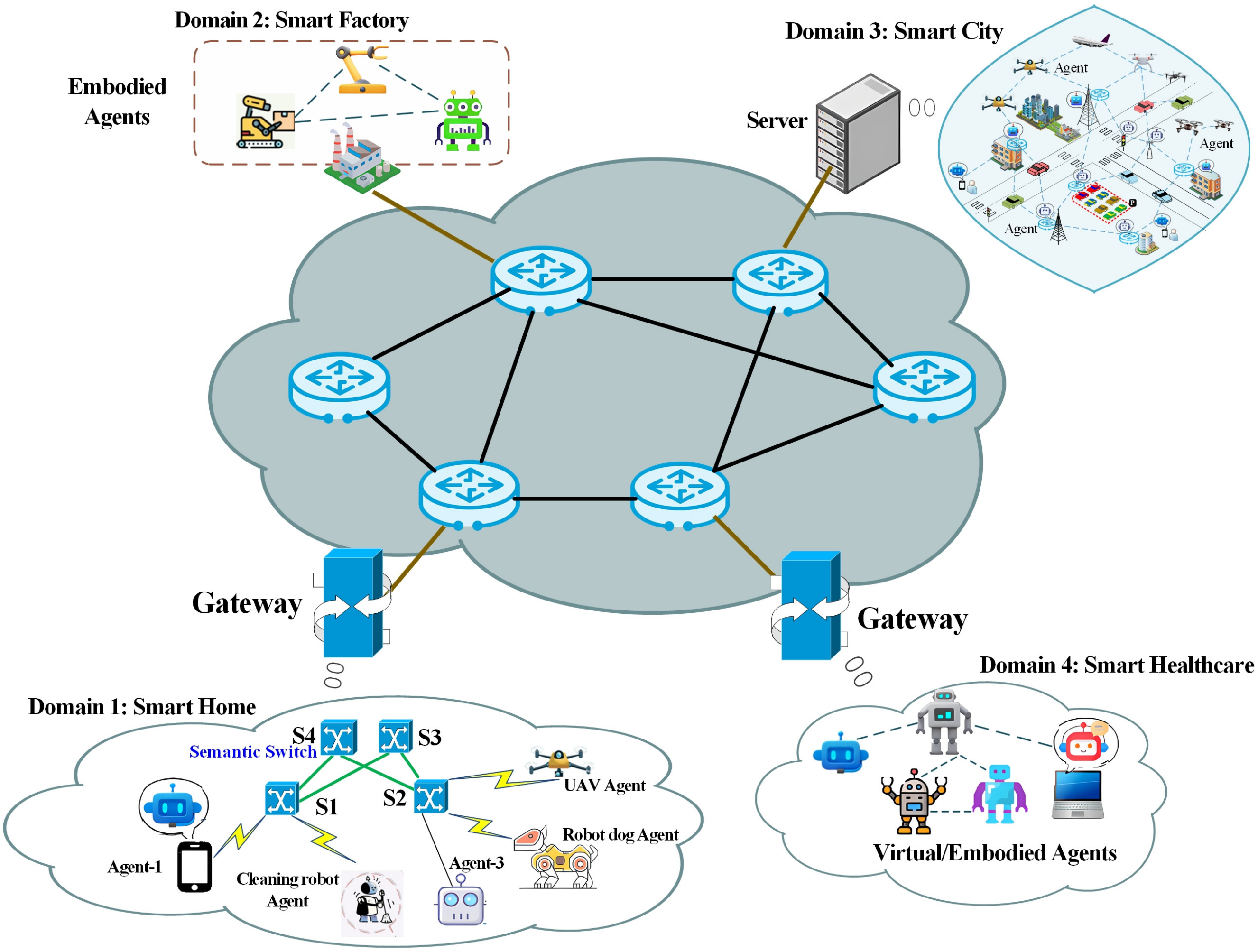

**Fig. 1.** An overview of IoA encompassing heterogeneous autonomous agents across diverse domains.

We make contributions as follows.

**1) A new switching architecture for IoA.** Under the *Reduce-Forward* principle, semantic switching makes communication and computation requirements endogenous to task execution. To maximize task effectiveness, network nodes derive new evidence from available data, reduce outstanding requests accordingly, and use the resulting residual requests to determine what information still needs to be generated, processed, and transmitted while preserving the consumer’s original acceptance semantics. A key feature of semantic switching is in-network semantic computing. A switch derives new evidence from received or cached data through authorized semantic processes, including semantic fusion, compression, reorganization, extraction, and inference. After verifying the evidence, the switch admits the supported claims and updates the residual request, which in turn determines what the network still needs to compute and communicate. Another key feature of semantic switching is a switching service for residual requests. We define the verifiable residual request as the object switched across domain. Its wire-visible fields bind the residual condition to a task, a version of its rule, and the evidence that supports the reduction, enabling downstream nodes to independently verify the reduction and determine how to continue the task. We turn the progress of agent collaboration into a verifiable, forwardable residual request.

**2) A new communication paradigm—a verifiable rule for eliminating unnecessary communication.** We establish when a switch can safely omit an evidence request. Given the claims already admitted, the switch can omit it if none of its possible answers can change the consumer’s acceptance decision under any admissible continuation in the current task epoch. The switch forwards the residual request with its supporting evidence, allowing the next domain to verify the omission and pursue any remaining valid path to completion.

**3) A protocol for task handoff and completion.** With the task rules and receiver’s knowledge, two evidence histories leave the same residual condition exactly when every admissible set of later observations yields the same acceptance decision for both. This grouping preserves every acceptance decision with the fewest distinct decision states. Switches combine compatible, verified evidence from different paths, retain its proof references, and bind an outstanding claim to an eligible provider. An authorized withdrawal before commitment prompts the designated owner to start a new epoch. Switches revalidate the surviving evidence and reopen claims that again need support. The owner checks the evidence against the original acceptance condition and records the acceptance decision and its receipt together.

# II. How the Distinctive Characteristics of the IoA Challenge Existing Switching Architectures?

## *A. What Distinctive Characteristics do IoA Hold?*

### 1. Massive, smart, and dynamic communication terminals

The IoA could eventually connect 900 billion of agents, well beyond the billions of human Internet users and the tens of billions of devices envisaged for the Internet of Things [4]. This leap in magnitude not only puts scalability pressure on the network architecture—900 billion-level agents bring corresponding rate of task initiation, the number of providers contacted per task, the lifetime of each binding, and the frequency of updates that need to be considered for scalability—but also triggers a qualitative change in network complexity.

Further, agents are not just consumers of capabilities; they’re also providers which externally share their all kinds of capabilities and are involved in agent collaboration. An agent can initiate a switching, choose a collaborator, and offer its own sensing, inference, or control capabilities to others. Its choice of peer follows from the task at hand and can change as evidence arrives. A provider may update its model while in service, a mobile robot may move out of range, and a software agent may be instantiated, migrated, or retired on demand [1], [3]. These dynamics change what a network has to track. A directory can advertise which providers offer a capability, but a switch must still check that the selected provider can supply an admissible answer for this task.

### 2. Different requirement, multi-semantic, multi-modal traffic patterns

Agents can switch **machine semantics** directly. These include raw observations, model parameters, tokens, prompts, feature vectors, and latent representations (we call **basic machine semantics**); describing of interrelationships, including priority, logic, or environmental metadata (we call **high-level machine semantics**). These types of traffic patterns have different requirements for the network, like delay, reliability, and bandwidth. Furthermore, with agent traffic patterns and the number of agents stacking up, the traffic scale of IoA will see a leap increase. China Telecom estimates a 60- to 600-fold increase in total IoA network traffic over a decade [5]. The switching question raised by this traffic pattern is which representations still contribute to the receiver’s decision.

### 3. Tight coupling, multi-dimensional heterogeneous resources

The IoA fundamentally expands the set of resources. Alongside **bandwidth**, **computation**, and **storage**, agent collaboration draws on three additional resource types: **data, models,** and **capabilities** [6], [7]. Among them, capabilities are the functions that agents make available to other agents, such as sensing, making decisions, and executing actions. Bandwidth, computation, and storage can each be quantified in units of capacity. Capability resources answer 'what tasks can be done, and with what quality and timeliness,' rather than 'how much is available.'

Furthermore, as shown in Table I, these six types of resource are not independent resources that can be easily substituted for one another; instead, they form a tight coupled structure around the same task, with five properties. (1). Strong interdependence. A shortage of any resource critical to the task can substantially reduce overall task effectiveness, even when the other resources are plentiful. (2). Temporal coordination. Resources must be available at the stages when they are needed and within the time windows imposed by the task. (3). Functional complementarity. Different types of resource contribute distinct functions. A task realizes their combined value only when the required functions can be used together. (4). Nonlinear returns. Increasing one resource does not necessarily yield a proportional improvement in task performance. The gain depends on how well the full set of available resources matches the task’s requirements. (5). Dynamic reconfiguration. As task objectives, environmental conditions, or node capabilities change, both the set of required resources and the dependencies among them can change during execution.

### 4. Task effectiveness driven network design goals

The traditional Internet is designed to deliver data correctly (Syntactic is correct), and network performance is typically optimized in terms of quality of service (QoS) metrics such as throughput, delay, and packet loss rate. In the IoA, collaborating agents experience network performance through the task they are trying to complete. Task-level quality of experience (QoE) therefore depends on the quality of the outcome, the semantic validity of the results, and the efficiency of coordination. For example, in disaster relief, the value of a network is reflected in whether area search and rescue can be completed within a limited time (like finishing 95% of area surveys within 2 hours), rather than whether the utilization of a single link is optimal [2], [8]. So, network design urgently needs to shift from 'QoS to **maximizing task efficiency**'.

We characterize **task effectiveness** along three dimensions. Quality captures the task success rate and the accuracy of the result. Time captures completion time, information freshness, and the extent of any deadline overrun. Resource cost accounts for bandwidth and compute capacity consumed, energy use, re-computation costs, and the opportunity cost of committing resources that could serve other tasks.

**Table I.** Multi-dimensional heterogeneous resources in IoA.

| | Bandwidth | Compute | Storage | Data | Models | Capabilities |
|---|---|---|---|---|---|---|
| **Scarcity signal** | Queues, loss, ECN | Queueing, timeouts | Evictions, fewer hits | Aging or missing data | Cold starts, version mismatch | Unavailability, failures |
| **Key distinction** | Divisible link rate | Model-specific work | Space for later reuse | Declining freshness | Discrete versions, switch cost | Scope, location, reliability |

### *B. Why Agent Collaboration Challenges Existing Switching Architecture*

In the IoA, the value of a semantic object depends on what it contributes to a task, instead of a property of the data itself. Three properties make that value difficult to capture in conventional QoS metrics, causing value-blind switching decisions by networks. (1) **Task dependence**. The same object can be decisive for one task and contribute little to another. (2) **Structural criticality.** The task’s execution history and the dependencies among collaborating agents determine which semantic objects lie on a critical path through the task graph. (3) **Time nonlinear of semantic value.** As information ages, its value to a task can decline nonlinearly, with abrupt drops at deadlines, plateaus, or inflection points.

Packet switching has long benefited from a design strategy that places intelligence at the endpoints and keeps the network core simple. Packet switching use header fields and queue state to decide which packets to forward, prioritize, or discard, but such a strategy alone leave switching decisions **blind to the value of each packet’s contents for the receiver’s current task**: mismatching between fair resource allocation for bits and system utility. (1) **Congestion control decisions overlook differences in recovery cost**. During Transformer inference, losing a packet that carries key–value (KV) cache state can cost seconds if recovery requires replaying the entire generated sequence. Retransmitting a lost packet carrying an ordinary token may take only milliseconds, a 1,000-fold difference. However, an active queue management (AQM) scheme that bases its drop probability solely on queue occupancy can assign both packets the same drop probability, despite this difference. (2) **Routing decisions overlook the nonlinear effect of delay on task utility**. In one industrial closed-loop control example, the success rate drops from 98% at delays below 10 ms to 65% at 10–20 ms. Beyond 20 ms, the control loop fails. With this stepwise response, even a small increase in delay can have a large effect if it crosses a threshold. OSPF sums configured link costs, and EIGRP can account for cumulative path delay, but neither metric captures how the value of a control update changes with its arrival time. Giving stale and fresh updates the same forwarding priority can waste bandwidth and lead the receiver to act on obsolete information [1].

## III. Semantic Switching Architecture

### *A. A Layered IoA Architecture*

Fig. 2 places semantic switching architecture at the network layer of a four-layer IoA architecture. At the **agent application layer**, an agent host acts as the consumer’s request issuer. The request issuer and the designated owner agree on the original acceptance condition over typed claims. The **semantic transport layer** supports service registration and discovery, maintains sessions across gateways, and coordinates bandwidth and processing resources through orchestration and congestion control. The **semantic network layer** places semantic switching alongside routing and addressing, identification, and security and privacy. Semantic switching replaces the addressed datagram with a verifiable residual request as the network-layer switching object. On the data plane, the request issuer sends the request, a capability provider supplies evidence, and the semantic switch reduces the request using the claims it admits after verifying the evidence. If a claim remains outstanding, the switch binds it to an eligible provider or peer and forwards the residual request with proof references. The receiving domain can then verify which combinations of further claims would satisfy the original acceptance condition. When the evidence suffices, the switch sends a proposed result to the designated owner. The owner checks the supporting evidence against the original acceptance condition in the current epoch, commits the result, and returns a receipt to the request issuer. On the control plane, the federated capability directory advertises coverage, and domain controllers install verifier keys and neighbor policies. The **semantic communication layer** encodes and processes the messages switched by these roles and uses local topology to forward them across adjacent links.

### *B. Principles of the Proposed Semantic Switching Architecture*

How can domains choose different execution strategies while preserving the consumer’s acceptance semantics? A verifiable residual request separates the decision state that captures progress toward acceptance from the evidence needed to verify that progress.

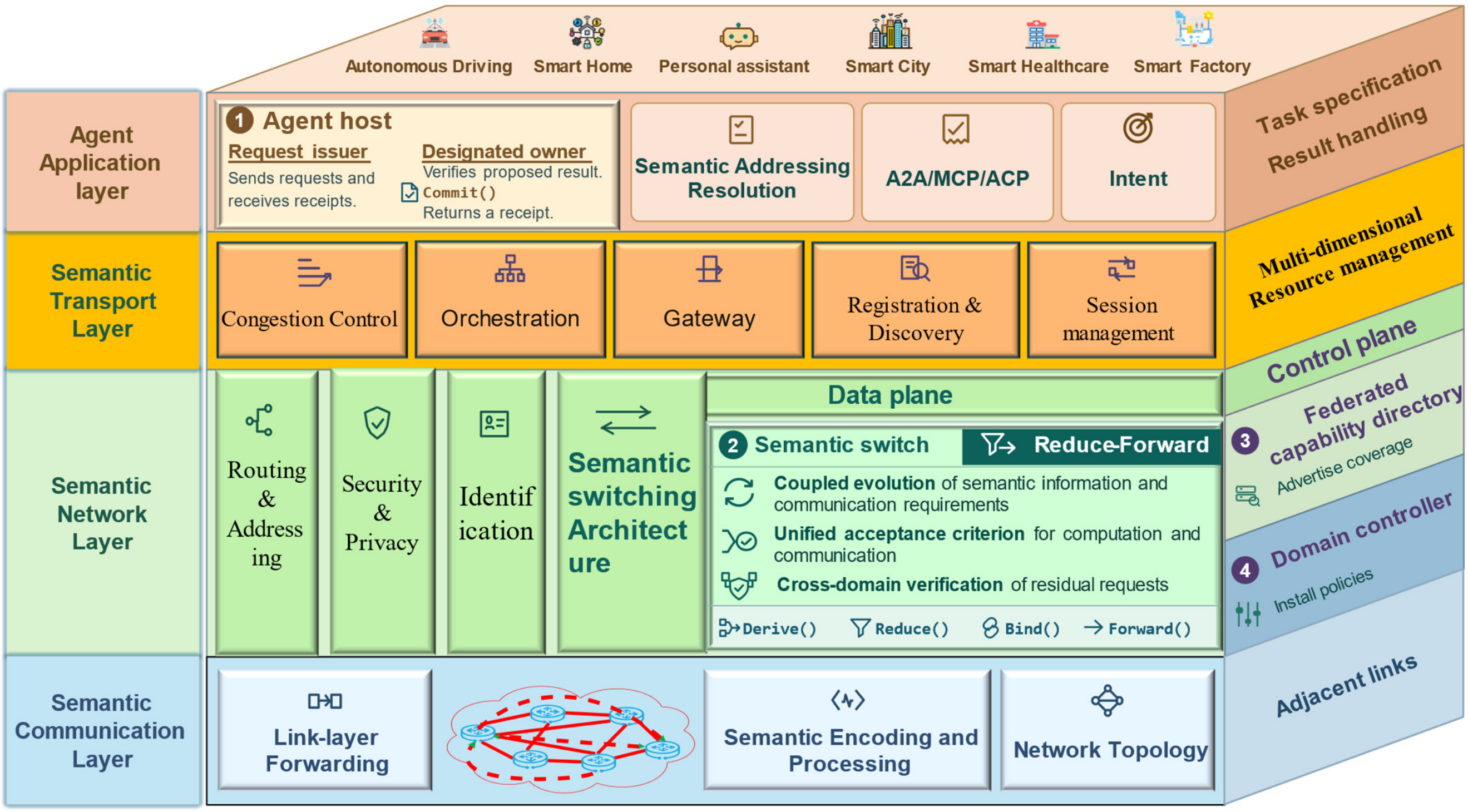

**Fig. 2.** Four-layer IoA architecture and the position of semantic switching in the network layer.

### 1. Represent progress by what would complete the request

Brzozowski’s derivative of a language describes which continuations lead to acceptance after a given prefix [14]. We replace the ordered prefix with a set of admitted claims. The residual condition specifies which sets of future claims would satisfy the original acceptance condition. For a fixed task profile and epoch, consider histories consistent with the receiver’s knowledge and a common set of admissible continuations. Every correct handoff must distinguish histories that yield different acceptance decisions for even one such continuation. Histories that agree on every continuation remain equivalent after the same update. The newly admitted claims and any compatible continuation together form an admissible continuation of both histories. One state per distinct residual condition thus preserves every acceptance decision with the fewest decision states.

### 2. Apply one criterion to computation and communication

Under the *Reduce-Forward* principle, a switch updates the residual request as it admits claims supported by verified evidence. Computation can thus change communication requirements, which in turn guide what the switch computes and transmits next. For each proposed computation or transmission to obtain evidence, the switch compares acceptance decisions with and without that step for every admissible outcome and compatible continuation. This includes claims enabled by subsequent computation, verification, or delivery. The switch may omit the step if the decisions always agree.

### 3. Make progress verifiable across domains

Within an epoch, merging compatible claims by set union makes the residual condition independent of arrival order and duplication [15]. Different evidence records can justify that condition. The residual identifier selects the condition, and proof references identify the supporting evidence records. The receiving domain verifies the reduction against the original acceptance condition and independently determines which computations and transmissions it can safely omit when gathering evidence.

## *C. Definition of Semantic Switching*

**Semantic switching** is a cross-domain network service whose switching object is a **verifiable residual request**. The consumer can require an inference, complete delivery of an original data object to a specified recipient, or both. Participating nodes process data and use verified evidence to reduce the request. The residual request guides subsequent computation and communication. The designated owner commits the result against the original acceptance condition. The service aims to maximize **task effectiveness** as measured by result quality, completion time, and resource cost. A consumer can specify acceptable quality and freshness while delegating the choice of an eligible source or processing location. Table II compares the resulting service with circuit and packet switching.

**Semantics** in the semantic switching architecture describe how newly admitted claims change the combinations of further claims that would satisfy the original acceptance condition. A video can serve as input to an inference, as the object to be delivered, or in both roles. The acceptance condition determines which representations can serve each purpose.

A **claim** is a statement relevant to the task’s acceptance condition. An outstanding claim still requires supporting evidence. **Evidence** is verifiable information supporting a typed claim. Each evidence record identifies the claim, the evidence issuer, the record’s scope and validity interval, and the information required to verify its origin and, where applicable, its derivation. The evidence for an inference identifies the input objects and the authorized computation. An evidence record for complete delivery identifies the intended recipient and the original object that the recipient has reassembled and verified. A task profile specifies the claim types, trusted evidence issuers, admissible derivations, and rules for freshness and disclosure. For each authorized operation, the profile specifies its inputs and the claims or data it can produce. The task instance binds the profile to its subject and time window. For delivery, it also specifies the recipient and the expected digest of the original object. The receiver admits a claim after verifying the supporting evidence against the task profile. When a condition requires independent sources, their identities also enter that check.

A task epoch fixes the rules and validity assumptions under which admitted claims can be used together. Let $F$ denote the original acceptance condition, expressed as a positive Boolean function on a finite set of typed claims, $E$ the set of admitted claims in this epoch, and $X$ an admissible set of future claims. Equation (1) defines the residual condition evaluated on $X$.

$$r_E(X) = F(E \cup X) \tag{1}$$

At task handoff, a switch sends the residual request to an eligible peer together with a verifiable link to the original acceptance condition and the records supporting the reduction. The peer can check the residual condition and determine which data it needs for the remaining work. The proof references let that peer verify progress even when the original data follow a different path. If evaluating the residual condition on the empty set yields true, the switch can send a proposed result to the designated owner. The owner checks the evidence records against the original acceptance condition in the current epoch, commits the result, and returns a receipt bound to that task instance and epoch. An authorized revision establishes a new epoch in which the surviving evidence is evaluated under the applicable rules.

### *D. What Survives a Task Handoff*

An inference and a delivery confirmation can arrive in either order. For a compatible set of newly admitted claims $H$ in the same epoch, a switch updates the residual condition according to (2).

$$r_{E \cup H}(X) = r_E(H \cup X) \tag{2}$$

Both sides of (2) evaluate the original acceptance condition on the union of previously admitted claims, newly admitted claims, and admissible future claims. Set union absorbs a duplicate and permits compatible claims to arrive in either order. Two histories are interchangeable for this decision exactly when their residual conditions agree on every admissible future. To see necessity, choose a future on which the residual conditions differ. A recipient given the same decision state for both histories must then give a wrong answer in one of them. For sufficiency, the common function processes future claims by (2) and evaluates present acceptance on the empty set. The equivalence applies to the acceptance decision within an epoch, with eligibility information fixed or included in the state [14]. Two transfers with the same outstanding delivery claim can still lack different byte ranges. The recipient tracks these ranges separately.

Under a common original acceptance condition and a family of admissible sets of claims closed under union, two independently obtained equivalence classes of residual conditions can be merged by taking the class of the union of their verified histories. Replacing either history by an equivalent one leaves the union’s decision unchanged because the other history and every allowed future together form an allowed continuation. Thus merge is associative, commutative and idempotent [15]. A receiver can replay the admitted claims or use a compiled merge table whose entries have the same interpretation.

The same test applies before a switch sends data, requests an observation, or runs a computation. If a step can contribute just one claim $a$, the switch may omit it in the current epoch when

$$r_E(X \cup \{a\}) = r_E(X) \quad \text{for every admissible } X \tag{3}$$

In (3), $X$ ranges over admissible sets of future claims compatible with $a$. A step can also enable several claims or supply inputs to later operations. For each admissible continuation, the switch compares the claims established with and without that step, including those enabled by subsequent computation, verification, or delivery. It may omit the step when the two sets yield the same acceptance decision in every case. Consider a transfer missing one segment. Receiving that segment enables the recipient to verify the complete object and certify delivery, even when the switch has already completed its inference.

**Table II.** Comparison of circuit, packet, and semantic switching.

| Service property | Circuit switching | Packet switching (IP) | Semantic switching |
| --- | --- | --- | --- |
| **Switching object** | Reserved circuit/Resource | Addressed datagram/Syntactic | Verifiable residual request/Semantic |
| **Core principle** | Connection establishment | Store-Forward | Reduce-Forward |
| **Communication requirements** | Specified at connection setup | Generated by applications | Evolve as the network admits claims |
| **Transmitted content** | Determined by endpoints | Determined primarily by endpoints | Determined jointly by endpoints and the network |
| **Information processing location** | Primarily at endpoints | Primarily at endpoints | Jointly at endpoints and within the network |
| **Primary role of switch** | Allocate resources to the connection | Select the output port for each packet | Determine what information still needs to be acquired, generated, processed, and transmitted |
| **Binding** | Incoming channel to outgoing channel | Destination prefix to outgoing interface | Residual request to a computation, provider, or delivery path |
| **Decision point** | At call setup | On arrival of a datagram | After admitting claims, before the next computation or transmission |
| **State at handoff** | Bearer traffic on the assigned channel | Datagram header and payload | Residual condition and references to the original acceptance condition and supporting evidence |
| **Network optimization objective** | Quality of service for each connection | Data transfer performance | Task effectiveness |

## *E. Switching Object and Message Formats*

We define four types of Semantic Switching Messages (SSM). ***MSG_REQUEST*** carries the residual request. ***MSG_EVIDENCE*** carries an evidence record, such as an inference record or the recipient’s signed confirmation of complete delivery. ***MSG_RESULT*** carries a proposed result and its proof references to the designated owner or the owner’s signed receipt to the request issuer. An owner that also acts as the request issuer records the receipt locally. ***MSG_DATA*** carries the actual data. We represent an SSM as the tagged union

$$\langle \textit{Message type}(\tau), \textit{Instance key}(T), \textit{Epoch}(e), \\ \textit{Root profile digest}(d), \textit{Message Body} \rangle.$$

The first four fields form the common header. The *message type* selects the body format. The receiver uses the *instance key* and *epoch* to find the task and checks the *root profile digest* against the owner’s authorized profile.

It is noted that the ***MSG_REQUEST*** carries the switching object, a *verifiable residual request*. The $Message\ Body$ of ***MSG_REQUEST*** is

$$\langle Residual\ identifier, Proof\ references \rangle.$$

The *Residual identifier* initially selects the original acceptance condition in the task profile, and the *Proof references* set is empty. Each reduction preserves $T$, $e$, and $d$. The new *Residual identifier* selects the residual condition defined by (1), and the *Proof references* identify the evidence records that justify the change. The next domain follows the *Proof references* to verify the reduction from the original acceptance condition or a verified predecessor. It can also check a signed checkpoint issued by an authorized verifier.

***MSG_DATA*** carries an original object, an intermediate representation, or a segment of either. Its $Message\ Body$ is

$$\langle \textit{Target}, \textit{Object ID}, \textit{Data type}, \\ \textit{Offset}, \textit{Total length}, \textit{Payload} \rangle.$$

*Target* identifies the authorized processing node or delivery endpoint. *Object ID* is the digest of the complete object. An authenticated object description binds the digest to the type, byte length, and source. The task instance supplies this description for a requested original. For a derived representation, the processor signs the description and sends it in ***MSG_EVIDENCE***. *Data type* specifies the representation. *Payload* contains consecutive bytes starting at the zero-based *Offset*. *Total length* gives the object size in bytes. The *target* groups segments by task, epoch, and object ID, identifies missing ranges from offsets and payload lengths, and verifies the reassembled object against the authenticated description.

## *F. In-Network Semantic Computing*

The semantic switching communication is driven by the consumer’s remaining need for evidence, as expressed in a **verifiable residual request**. It defines 5 operations: **`Derive()`**, **`Reduce()`**,**`Bind()`**,**`Forward()`**, **`Commit()`**. The **agent host** acting as the designated owner executes **`Commit()`**, and **semantic switch**es perform the other four operations **(** shown in Fig. 3).

In-network semantic computing (INSC) is the process by which network nodes transform received or cached data into task-relevant information and use verified evidence to determine what the consumer’s request still requires. INSC centers on two coupled operations: **`Derive()`** and **`Reduce()`**. **`Derive()`** transforms available data into task-relevant evidence. **`Reduce()`** verifies the evidence, admits the supported claims, and updates the residual request. The residual request determines what the network should compute and transmit next. INSC couples two processes—the **evolution of semantic information** determines what the switch can establish from available data; the **evolution of communication requirements** determines which data to request or deliver, whom to contact, and which computation to run next.

**From data to evidence.** **`Derive()`** applies an authorized semantic process to received or cached data, performing semantic fusion, compression, reorganization, extraction, and inference. *Semantic fusion* combines observations from multiple agents into an estimate of the environmental state. *Semantic compression* encodes high-dimensional features, images, or video compactly while preserving task-relevant information. *Semantic reorganization* assembles information from multiple messages into structured records. *Semantic extraction* identifies objects, attributes, or events relevant to acceptance. *Semantic inference* derives new claims from admitted claims and observations. For each claim, **`Derive()`** produces an evidence record identifying the inputs and rule used. **`Reduce()`** checks the evidence record against the task profile before admitting the claim.

**From evidence to communication requirements.** **`Reduce()`** records the verified evidence and updates the residual request and its proof references. Under (3) and its extension in Section III-D, the switch may omit a computation or transmission if it cannot affect the acceptance decision, either directly or through subsequent operations. Guided by the updated residual request, the switch either invokes **`Derive()`** locally or uses **`Bind()`** to select a peer and **`Forward()`** to send the residual request.

**In short**, existing in-network computing enables network nodes to process data in transit. INSC further establishes a bidirectional coupling between computation and communication, whereby computational results reshape communication requirements, and the evolving requirements determine subsequent computations and transmissions under the same acceptance condition. Each participating domain can verify these decisions independently.

## *G. Semantic Switch Node Model and Switch Protocol*

The semantic switching architecture define four types of network entities. **Agent host**s issue requests, receive data, or act as designated owners. **Semantic switch**es process evidence and forward messages. **Agent host**s and **Semantic switch**es both can serve as capability providers to supply data or evidence. The **federated capability directory** advertises services and their coverage. **Domain controller**s install profiles, verification keys, resource limits, and neighbor policies. Fig. 3 traces how a semantic switch uses evidence to choose its next computation or transmission.

A request can require an inference, complete delivery of an original object, or both. The switch can verify an inference record and a delivery confirmation in either order. In Fig. 3, the verifiable residual request guides what the switch computes or sends next and whom it contacts.

**Request verification.** On receiving ***MSG_REQUEST***, the switch checks the instance key, epoch, and root profile digest. The switch follows the proof references in a residual request to verify the residual condition against the original acceptance condition. The *Active Request Table* holds the residual identifier, proof references, and binding for each active branch. The *Evidence Store* retains verified evidence whose dependency index links inputs to derived claims and to the requests that depend on them.

**Data caching and reuse.** The *Data Object Store* indexes original objects and intermediate representations by object ID. Each entry records the source, scope, access policy, and validity interval. The switch gives priority to objects needed by active requests. **`Derive()`** can read a cached object for inference. For delivery alone, **`Forward()`** reads the original bytes directly from the store. The residual condition identifies outstanding delivery claims. For each transfer, the target tracks received byte ranges by task instance, epoch, and object ID.

**Local computation and reduction.** For each outstanding claim, **`Reduce()`** checks the *Evidence Store* for evidence that meets the current task profile. If the switch needs new evidence, it matches the inputs of an authorized computation to objects in the *Data Object Store*. **`Derive()`** extracts, fuses, or infers information from the available data and produces an evidence record identifying the inputs and the rule used. **`Reduce()`** verifies locally derived evidence records and those received in ***MSG_EVIDENCE***. For each claim it admits, it stores the evidence record, updates the residual condition according to (2), and refreshes the proof references. The updated residual request can trigger another local computation or a request to a peer for a missing input. Before omitting a step under (3), the switch considers the claims that later operations could establish from its output.

**Binding and forwarding.** After each reduction, the switch releases obsolete bindings and compares the delay and cost of local and remote processing. **`Bind()`** selects an eligible host or switch for remote processing. The task specifies the delivery recipient. Routing protocols populate the *Semantic Forwarding Table* with candidate next hops, interfaces, and service metrics. **`Bind()`** selects a next hop toward the provider or recipient and records the peer, interface, lease, and evidence return path in the *Active Request Table*. **`Forward()`** sends the residual identifier and proof references in ***MSG_REQUEST***. The next switch verifies the reduction under the original acceptance condition and chooses its own processing strategy.

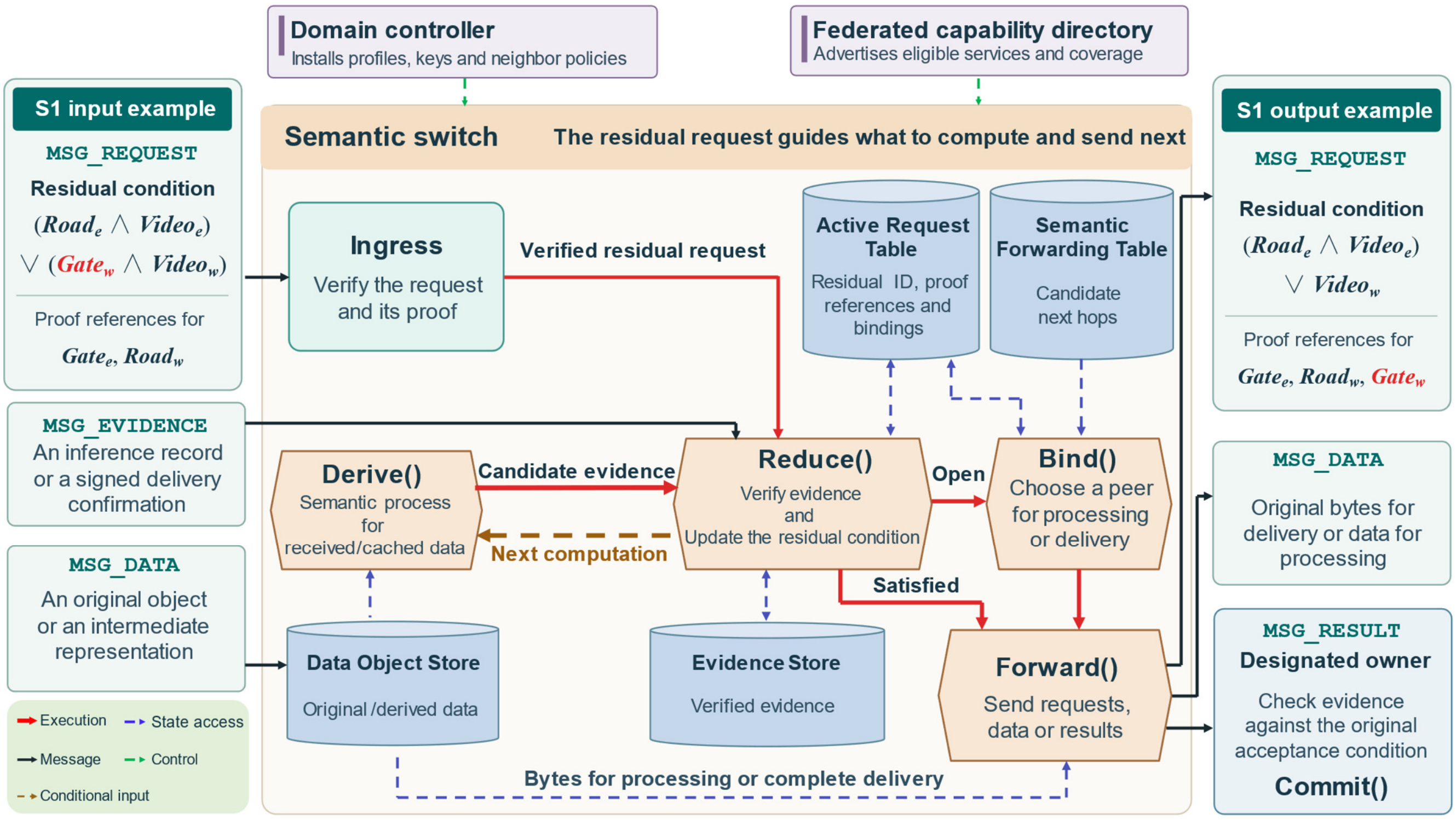

**Fig. 3.** How a semantic switch selects the next computation or transmission. In Section IV, S1 verifies the evidence for $Gate_w$ and forwards the residual request with an additional proof reference.

**Data transfer and delivery.** **`Forward()`** sends the required bytes separately in ***MSG_DATA***. For complete delivery, the recipient reassembles the original object, checks its length and digest against the authenticated description, and returns a signed confirmation in ***MSG_EVIDENCE***. **`Reduce()`** verifies the signature and checks the recipient, object ID, task, epoch, and profile digest before admitting the delivery claim.

**Completion and revision.** Once the verified evidence satisfies the request, **`Forward()`** sends a proposed result and its proof references to the designated owner in ***MSG_RESULT***. The owner checks the evidence records against the original acceptance condition in the current epoch and runs **`Commit()`** to record the acceptance decision and signed receipt atomically. The owner serializes commitments and epoch changes. If a correction, withdrawal, or policy change prompts the owner to start a new epoch, **`Reduce()`** uses the dependency index to find affected requests. It invalidates obsolete bindings and proposed results, revalidates surviving evidence records, and recomputes each residual condition from the original acceptance condition.

## IV. Smart Home Use Case—Choosing a Delivery Entrance After a Storm

After a storm, a resident asks which entrance a delivery robot can use. The gate must be open wide enough for the robot, and the road must be clear during the same observation window. A robot dog records the west road and a drone records the east road. The resident also wants the home recorder *HomeR* to receive the complete original video of the selected road.

For the entrance $i$, let $Gate_i$ denote sufficient gate clearance, $Road_i$ a clear road, and $Video_i$ complete delivery of its video to *HomeR*. Subscripts $e$ and $w$ identify east and west. In Domain 1 of Fig. 1, the resident’s phone acts as request issuer and designated owner. It sends ***MSG_REQUEST*** through S1 and S3 to S2 for $(Gate_e \wedge Road_e \wedge Video_e) \vee (Gate_w \wedge Road_w \wedge Video_w)$. The task specifies *HomeR* and the authenticated length and digest of each video.

The robot dog sends its video to S2 in ***MSG_DATA***. At S2, **`Derive()`** analyzes the video and infers $Road_w$. **`Reduce()`** checks the source, observation window, and inference rule. It admits the inferred claim and verifies the east gate controller’s report before admitting $Gate_e$. The residual condition is $(Road_e \wedge Video_e) \vee (Gate_w \wedge Video_w)$. S2 forwards the residual request through S4 to S1 with the task instance, epoch, root profile digest, and proof references.

S1 verifies the reduction. Since $Road_w$ holds, S1 can omit a second inspection of the west road under (3). Instead, **`Derive()`** uses a cached sensor reading from the same window to compare the west gate opening with the delivery robot’s width. **`Reduce()`** admits $Gate_w$, leaving $(Road_e \wedge Video_e) \vee Video_w$.

$Gate_w$ and $Road_w$ suffice to recommend the west entrance. Delivering the west video alone requires no scene analysis. Under the original acceptance condition, selecting the west entrance still requires $Video_w$. S1 therefore requests the original west video from S2 and defers contacting the drone. **`Bind()`** uses the Semantic Forwarding Table to select a peer toward *HomeR*. **`Forward()`** sends the peer the residual request with proof references in ***MSG_REQUEST*** and the original bytes in ***MSG_DATA*** with *HomeR* as the target. While $Video_w$ is pending, the drone’s video could still establish $Road_e$ through analysis and $Video_e$ through delivery to *HomeR*.

*HomeR* reassembles the west video, checks its length and digest, and returns a signed confirmation in ***MSG_EVIDENCE***. At S1, **`Reduce()`** verifies the confirmation and admits $Video_w$. S1 omits both transmission and analysis of the east video under (3). S1 sends ***MSG_RESULT*** to the phone, which verifies all three west evidence records against the original acceptance condition in the current epoch. **`Commit()`** records the acceptance decision and signed receipt locally.

With packet switching, the phone application coordinates video analysis, gate verification, and video delivery. Each intermediate result must reach the application before it can direct the next step under this policy. With semantic switching, S1 verifies the residual request from S2 and defers the drone request. Once S1 verifies *HomeR*’s signed confirmation of complete delivery of the west video, it can safely omit both transmission and analysis of the east video without further coordination with the phone.

## V. Research Opportunities

### *A. Compiling Task Requests into Verifiable Residual Requests*

How fine must a claim be for independently operated switches to agree on which communications a task still needs? A common request language needs a rule for preserving distinctions across applications. A designated owner can fix the subject, observation window, evidence issuer policy, and permitted derivations, then approve an acceptance condition over typed claims. The appropriate granularity depends on that family of acceptance conditions. Two observations may share a claim type and still require different values or provenance fields whenever substituting one for the other could change acceptance in a legal continuation. A compiler could start from a compact vocabulary and split a proposed class whenever it finds such a distinguishing continuation.

For a finite positive Boolean acceptance condition, the residual condition has a useful canonical description under unrestricted combinations of future claims. It is the family of inclusion-minimal sets of further claims sufficient for acceptance. A continuation qualifies exactly when it contains a member of this family. Two residual conditions are equivalent precisely when their families coincide over the same claim universe. A reduced ordered decision diagram can represent the associated Boolean predicate and update it when a claim is established, without enumerating the minimal sets [16]. The research problem is to characterize which rule families admit fast incremental updates and short justifications that a peer can replay, including profiles that constrain which claims may occur together. Given the same profile and admissible futures, a switch may omit an evidence request before dispatch when none of its possible contributions changes the acceptance decision in (3). The placement decision at each eligible verifier compares the downstream work that remains avoidable before dispatch with the cost and critical-path delay of obtaining and checking the proof. A placement study could compare endpoint and in-network verification under the same source observations, arrival times, evidence rights, and resource budgets. Work spent before the decision to omit a request and time to owner commitment would measure the effect of verifier placement under that replay.

### *B. Scalable Interdomain Capability Routing*

What must a domain advertise for a peer to route a residual request well, and which changes can remain local? Capability discovery [3] and semantic routing [11] provide candidates for a binding. Agent-GW [17] exchanges summaries across domains. A change in the residual condition can alter which capability the network needs after each reply. A routing policy must therefore choose a sequence of bindings contingent on the evidence that actually arrives. Joint addressing of task, capability, and state could resolve a profile-scoped claim to a capability whose current service offer covers the task’s timing, evidence issuer, and disclosure requirements. Path cost includes the time and resources to acquire inputs, run an admissible composition of capabilities, and deliver its evidence to the owner [25].

Fix the quality threshold and resource budget. Score each eligible next hop by the minimum expected cost under a causal continuation policy. A valid commitment by the deadline incurs its elapsed time. Any other outcome incurs a specified time penalty greater than the deadline interval. A full-state benchmark knows the current network state and follows the same model of future observations, without advance knowledge of their outcomes. If each eligible next hop advertises bounds on its expected cost under that objective, including downstream bindings, a switch can choose locally whenever one candidate’s upper bound lies below every other candidate’s lower bound. Overlap leaves the ranking unresolved by these bounds. If two states look identical to the peer yet have disjoint sets of next hops within the tolerated excess cost, a deterministic choice based on that view must exceed the tolerance in at least one state. The open problem is to characterize the tradeoff between excess commitment cost relative to the full-state policy and interdomain update traffic under mobility, load changes, and composite capabilities, while preserving reachability as residual requests and bindings change.

### *C. The Capacity Region of Semantic Congestion Control*

Task-oriented orchestration already coordinates connectivity, computation, data, and models [6]. Semantic switching also lets a verifier prevent work from reaching a downstream queue. The order of service therefore enters the workload model. Consider rates of externally admitted tasks classified by original acceptance condition, each with a specified target for valid completions. For each resource under a given causal policy in steady operation, define the mean work charged per admitted task of each class. Count link transmissions, evidence generation, verification and occupied storage time in their respective units. Charge the work already spent on branches later retired, including any cancellation traffic, and apportion a shared verification across the tasks that use it so its cost is counted once. Stability requires the sum over classes of admission rate times mean work per task at each resource to fit its long-run service capacity. Verification can change which resource becomes the bottleneck even at a fixed external task arrival rate. Work per task changes with the verification schedule and with the other classes sharing the verifier. Data freshness, compatible model versions and evidence issuer permissions determine which schedules can produce admissible evidence.

The capacity region would comprise those arrival rates for which one causal policy simultaneously attains the completion targets and keeps the time averages of expected backlogs finite. A central question is when the per-resource load tests characterize this region and when synchronization or shared evidence imposes additional constraints. Congestion prices could estimate the opportunity cost of work at each resource. A scheduler could then prioritize verification by the downstream work it can still avert before dispatch, accounting for what delays at the verifier do to other tasks. With delayed queue reports, several switches may rebind tasks to the same apparently idle provider before any switch sees the resulting backlog. A controller could stagger these decisions. How much feedback delay can it tolerate while keeping queues stable and meeting timely completion targets? Weighted max-min fairness over timely valid completions would provide a service objective across tenants. Accounting for their admitted and offered rates would expose exclusion at admission. The theoretical target is a scheduling policy with a provable stability region and an explicit tradeoff between timely completion, fairness, and the measurement traffic needed to locate the current bottleneck.

## *D. End-to-End Guarantees for Task Effectiveness*

A deadline guarantee for a residual request must survive decisions made before the next piece of evidence is known. Even when every possible evidence outcome has a feasible schedule in isolation, those schedules may require incompatible actions before the switch can distinguish the outcomes. A proposed admission contract would specify the covered evidence scenarios and the service bounds each domain undertakes to provide. The question is whether one policy, using only observations available at each decision, can preserve the consumer’s quality threshold, deadline, and resource budget throughout the switching. One approach is to compute the states from which the designated owner can still commit on time. The model would track the residual condition, evidence records and their validity intervals, work already dispatched, unspent budget, and enforceable reservations across domains. Start from states where the owner can verify and commit within budget and deadline. Reasoning backward, group possible scenarios by the observation each action reveals. Keep a state if one action leads to a feasible state for every possible observation. Scenarios that still look identical to the switch must share its next decision.

A switch may defer a binding while a single causal policy can still meet the contract in every covered scenario. The supremum of those safe deferral times gives the latest-start bound for that binding. Whether two alternative branches can share a reservation depends on whether the evidence that distinguishes them arrives before either must start. Concurrent branches must account for shared bottlenecks and leave time for the owner’s final check. A receiving domain could use a compact certificate of the remaining service commitments to check whether its local schedule preserves the original guarantee. A hard deadline for a positive result requires a qualifying set of evidence records to be obtainable within the agreed service bounds in every covered scenario. For stochastic arrivals, an alternative is to bound the joint probability of violating quality, time, or cost, accounting for shared queues and correlated source outages. The attainable frontier relates the fraction of offered tasks admitted to the fraction validly committed within all three requirements. It would quantify the resource cost of guaranteeing a deadline while retaining opportunities to omit unnecessary communication.

## *E. Toward a Theory of Semantic Switching*

Semantic information theory identifies equivalence among representations of a meaning [12]. Pragmatic information theory identifies meanings that induce the same optimal action under a given objective [13]. Can the same further evidence complete one residual request while leaving another open? A switch may omit an evidence request before dispatch if admitting any of its possible answers preserves the acceptance decision for every admissible continuation. The same decision criterion gives a coding problem with receiver side information. Fix a task profile and epoch with finitely many histories of admitted claims, finitely many receiver states, and a common set of admissible continuations. The sender observes its history. Only the receiver observes its local claims. Both domains know which pairs of histories and receiver states are possible. Construct a graph $G$ with histories as vertices. Join two histories when some receiver state is compatible with both and, after its local claims are admitted, some common continuation gives different acceptance decisions. Applying Witsenhausen’s zero-error coloring argument (1976) [18] to the residual condition gives the minimum width $b$ in bits for a single fixed-length, one-way identifier that preserves the decision without error.

$$b = \lceil \log_2 \chi(G) \rceil \tag{4}$$

Here $\chi(G)$ is the smallest number of colors needed to give adjacent histories different colors. Adjacent histories must receive different identifiers because one decoder input would otherwise require two decisions. Conversely, given a color and its own state, the receiver obtains the same decision from every compatible history of that color for each continuation. Equation

(4) counts only the decision identifier. The task handoff also binds it to the task profile and carries proof references. A separate question is how many proof bytes and verifier operations the receiving domain needs to trust that state, given the evidence records it can already retrieve.

The value of acquiring another evidence record can be estimated before dispatch. Under a joint model of source outcomes in a fixed observation window, let $Y$ be the acceptance decision for the realized admissible claims under the original acceptance condition and $Z_q$ the outcome of a candidate evidence request $q$, including timeout. At observed history $h$, $I(Y; Z_q \mid h)$ measures the expected reduction in uncertainty about $Y$. Dividing this gain by the expected time to obtain and check the reply gives a benchmark for ordering evidence requests. Its ranking can be tested against time to a valid commitment because even a predictable reply may supply the signed evidence record required for a proposed result. A forwarding hop can leave uncertainty unchanged. Even at zero conditional entropy, a predictable positive acceptance decision still requires the designated owner to verify sufficient evidence before committing the result. A performance theory could translate decision and proof traffic into service time on bottleneck links, and trace dependent observations and checks along the critical path. The resulting targets are a lower bound on time to a valid commitment and an upper bound on sustainable valid commitments per second. How closely can a causal policy approach both when verification order determines which switches enter downstream queues?

### *F. Cross-Domain Recovery after Evidence Withdrawal*

Two task handoffs can convey the same residual condition and still require different communication after the same evidence record is withdrawn. The designated owner authorizes a new epoch, in which the switch revalidates surviving evidence records and recomputes the residual condition from the original acceptance condition. How much evidence history must a domain retain to repair the request locally, and how much of that history can it leave with an authorized custodian? Within an epoch, the peer needs to distinguish histories whenever some admissible continuation separates their decisions. To support local recovery as well, it must distinguish histories whenever an allowed withdrawal followed by a common continuation separates their decisions after revalidation. This stronger equivalence identifies the additional state required by recovery. For a proposed result that requires evidence, fix a positive Boolean acceptance condition and a finite set of evidence records. Consider every inclusion-minimal set of base evidence records sufficient to justify the proposed result, across all authorized derivations. As in the provenance algebra of Green, Karvounarakis, and Tannen (2007) [19], joint premises and alternative derivations play distinct roles. Suppose the revision removes evidence records, preserves all other admissibility rules, and leaves every surviving support verifiable. The proposed result loses its justification exactly when the withdrawals intersect every such set. If every subset of base evidence records is an admissible withdrawal, the minimum hitting-set size is the fewest individual withdrawals that can invalidate the proposed result.

This criterion turns the dependency index into a research problem in choosing which alternative justifications to retain, where to keep them, and which changes require new communication. A domain can retain enough authorized evidence for local repair or ask a custodian to revalidate an opaque reference at revision time. Selective disclosure then has an operational price measured in recovery calls, proof bytes, and time to reopen the affected bindings. If a proof reference persists across tasks, recipients that pool their handoff transcripts may link observations to the same evidence issuer. A custodian could issue task-scoped references and resolve them when a withdrawal requires repair. A useful comparison would hold the withdrawal policy and the owner’s authority fixed, and measure how much pooling transcripts improves the recipients’ ability to infer withheld attributes of evidence issuers beyond what their authorized views and the recomputed residual conditions already disclose.

## VI. Practice and Deployment

### *A. Scalability and Robustness of Semantic Switching*

**Locality of State and Control.** Each semantic switch maintains one *Active Request Table* entry per active branch and releases obsolete bindings after each reduction. The *federated capability directory* advertises service coverage for groups of providers. Membership changes can remain local while that coverage remains valid. **`Bind()`** selects a next hop from the local *Semantic Forwarding Table* under policies installed by the *domain controller*.

Considering the case of 900 billion agents, if one in every 1,000 agents is active and each active agent initiates one task every 10 seconds, the aggregate offered load reaches 90 million new tasks per second. **The key to scalability lies in keeping the state and control overhead at each gateway proportional to its local workload.** In steady state, a gateway’s mean number of live bindings equals its task admission rate multiplied by the mean total binding time across all branches per admitted task. If 450,000 ingress gateways share this load equally, two five-second bindings per task and four updates per second per binding imply an average of 2,000 active bindings and 8,000 updates per second at each gateway. As the agent population grows, operators can distribute additional tasks across more gateways.

**Bounded Processing and Storage Overhead.** Each semantic switch limits the number of concurrent branches and the storage allocated to each branch, including its proof references. Separate quotas cover compiled profiles, the *Data Object Store*, and the *Evidence Store* with its dependency index. Parallel branches and retries across domains share a per-task budget for fan-out, binding lifetimes, proof bytes, verification, and computation. Admission control defers work that would exceed processing or storage capacity. Among eligible options that meet the deadline, the switch favors local computation when expected downstream savings exceed the added retrieval, verification, computation, and storage costs in common resource units.

**Distributed Progress and Fault Recovery.** Equation (2) lets switches merge compatible claims in any order within an epoch. At handoff, the sender retains the residual request and supporting evidence until a peer or authorized repository confirms durable storage in a separate failure domain. If S1 fails after a handoff in the example of Section IV, its peer can verify the evidence for the west gate and road and resume delivery of the original video from S2 to *HomeR*. Valid cached policies and bindings sustain ongoing work during controller outages.

Designated owners can partition tasks by instance key and replicate each partition. One authorized writer per task serializes epoch changes and commitments, with a quorum of replicas confirming each write. On failover, the new writer fences its predecessor and recovers the epoch and any recorded receipt. Because **`Commit()`** atomically records the acceptance decision and its signed receipt, the new writer can return the original receipt for duplicate proposals for the same task instance and epoch without committing the result again.

### *B. Incremental Deployment over IP*

Semantic switching supports both native network-layer deployment and incremental deployment over existing IP networks. Operators can start with a single task profile by enabling semantic switching at selected gateways. Participating agent hosts and switches exchange SSMs over authenticated transport connections, while intermediate IP routers retain their existing forwarding tables. Operators can replay completed tasks against existing applications before enabling live service and redirect new requests to those applications for rollback. Additional domains can join independently by installing compatible task profiles, verification keys, and neighbor policies. Gateways can progressively extend their functions from forwarding to evidence verification, residual request reduction, and in-network semantic computing.

## VII. Related Work

Table III shows the fundamental differences between this work and others.

Zhang et al. [2] propose an architecture that consists of three layers (intention extraction and understanding, semantic encoding and processing, distributed autonomy and collaboration layer), four entities (embodied communication, network, and application agent), and four stages (perception-memory-reasoning-action) for semantic-based agent communication networks. The semantic-based agent communication networks in [2] is more focused on examining how a sender encodes meaning for transmission and how a receiver reconstructs it, by semantic encoding. As a physical-layer semantic communication, its central question is how to convey task-relevant information with fewer bits. Compared to this work, this article develops network-layer semantic communication as a network-layer service whose switching object is a verifiable residual request. That determination guides routing, caching, computation, reuse, and cross-layer scheduling.

TONA [6] translates task objectives into requirements for network, computing, and model services. A task anchor manages the task lifecycle, while scheduling and execution functions coordinate resources across participating nodes. The scheduler adapts assignments to resource availability and the quality required by the task. Compared to this work, this article determines which capabilities still need to be scheduled at all; and our architecture provides verifiable evidence sufficient to establish that a planned communication can be safely omitted.

GoAgentNet [20] uses a shared knowledge graph to connect intent interpretation, agent selection, and network policy. Its network layer transmits compact semantic representations selected for their contribution to the task. The application reports the importance of information to the network, and feedback on network conditions guides subsequent decisions about what to transmit and how to allocate resources. Compared to this work, our architecture enables orchestrators using different policies to preserve task progress and apply the same acceptance semantics across a task handoff.

In agent-defined architecture (ADA) [21], system and service agents translate intents into objectives, dependencies, and resource requirements. Network agents execute the subtasks and monitor their progress. Where ADA revises the execution plan, this article identifies which part of a prior decision must reopen when evidence is withdrawn. Two histories can yield the same residual condition yet depend on different evidence records. In an owner-authorized new epoch, revalidating the surviving evidence records determines which requests become relevant again.

Active networks [22] propose active capsules that carry programs through the network. A capsule can access state at an intermediate node and leave a partial result for later capsules. These facilities support filtering, fusion, and pruning within the network. The capsule program determines which observations to retain and what to send onward. Compared to this work, our architecture defines a common protocol contract for programs running on different nodes, restricting their externally visible actions to protocol operations that the receiver can verify; and this article specifies when independently computed results can be merged across switches.

**Table III.** How related architectures handle task progress and subsequent communication.

| Domain | Work / Ref. | Principal contribution | Track | Equiv. | Merge | INSC | Omit | Eff. | Handoff | NetSem. | Arch. |
|---|---|---|---|---|---|---|---|---|---|---|---|
| **Agent and task networks** | Zhang et al. [2] | Comprehensively explore state-of-the-art semantic-agent communication network technologies. | ✓ | ✗ | ✗ | ✓ | ✗ | ✓ | ✗ | ✗ | ✗ |
| | TONA [6] | Translate task requirements into coordinated allocations of communication, computing, and model resources. | ✓ | ✗ | ✗ | ✗ | ✗ | ✓ | ✗ | ✗ | ✗ |
| | GoAgentNet [20] | Link user goals to agent orchestration and selective transmission of semantic representations. | ✓ | ✗ | ✗ | ✓ | ✗ | ✓ | ✗ | ✓ | ✗ |
| | Agent-GW [17] | Route subtasks across domains using capability summaries and shared working memory. | ✓ | ✗ | ✗ | ✓ | ✗ | ✗ | ✗ | ✗ | ✗ |
| | ADA [21] | Translate intents into dependent subtasks and revise execution plans through network feedback. | ✓ | ✗ | ✗ | ✓ | ✗ | ✓ | ✗ | ✗ | ✗ |
| **Classic network designs** | Active networks [22] | Execute user-supplied capsule programs against local state at intermediate network nodes. | ✓ | ✗ | ✗ | ✗ | ✗ | ✗ | ✗ | ✗ | ✗ |
| | ICN [9] | Retrieve signed named data through Interest aggregation, adaptive forwarding, and in-network caching. | ✗ | ✗ | ✗ | ✗ | ✗ | ✗ | ✗ | ✗ | ✗ |
| | SDN [23] | Let an external controller install flow rules in the forwarding hardware. | ✗ | ✗ | ✗ | ✗ | ✗ | ✗ | ✗ | ✗ | ✗ |
| | DTN [24] | Transfer custody of stored messages across regions with intermittent network connectivity. | ✗ | ✗ | ✗ | ✗ | ✗ | ✗ | ✗ | ✗ | ✗ |
| **This work** | **Semantic switching** | Verify and forward the residual request under the consumer’s original acceptance condition. | ✓ | ✓ | ✓ | ✓ | ✓ | ✓ | ✓ | ✓ | ✓ |

**Track** = Track Partial Progress. **Equiv.** = Recognize Equivalent Progress. **Merge** = Merge Progress Consistently. **Track**, **Equiv.**, and **Merge** ask whether nodes retain intermediate task results, distinguish histories by their acceptance decision on every admissible continuation, or merge compatible progress independently of order, grouping, and duplication. **Omit** = Reduce Communication in Network, meaning that a switch can omit an evidence request before sending it when no admissible reply, even together with later evidence, could change the task’s acceptance decision. **Eff.** = Maximize Task Effectiveness. **Handoff** = Verifiable Task Handoff, meaning that a receiving domain can verify what remains to be established under the original acceptance condition. **NetSem.** = Network-Layer semantic communication which means that the architecture specifies semantic units as objects of transfer at the network layer and assigns that layer responsibility for their delivery. **Arch.** = Switching Architecture which denotes a network-layer switching service that defines the switched object and how successive nodes advance a task toward its acceptance condition.

In ICN [9], consumers request content by name and can retrieve matching data from either a producer or a cache. Forwarders can aggregate compatible Interests for the same named content. Our semantic switching architecture extends this idea by determining whether different content objects have the same effect on what the receiver still needs to establish to satisfy the task’s acceptance condition.

Agent-GW [17] combines semantic routing with shared working memory to coordinate agents across administrative domains. Gateways decompose complex intents into subtasks and match them to capabilities under trust and privacy policies. Capability summaries guide selection of the destination domain, which selects the executing agent. Working memory preserves structured context across workflow steps. Compared to this work, this article requires the network to answer 'what acceptance conditions have been met by the received evidence, what is still missing, and when can the results be submitted'.

In short, these mechanisms differ in what a network node decides. The network agents of [2] decide how to achieve semantic aggregation. GoAgentNet [20] decides which semantic representations are worth transmitting, TONA [6] decides how to allocate resources, and Agent-GW [17] decides who to assign tasks to. ADA [21] decides how to decompose a task and adapt its execution plan. In active networks [22], the program carried by a packet determines how intermediate nodes process it. An SDN [23] uses controller-installed rules to determine which action to apply to a packet. ICN [9] decides which interface to use for an outgoing Interest, and Delay-tolerant networking (DTN) [24] decides when to forward a message. Our semantic switch makes an earlier decision: before sending an evidence request, it determines whether any admissible reply could still change the task’s acceptance decision. The domain that takes over the task can independently verify that decision.

## VIII. Conclusion

This article proposes semantic switching architecture, with the *Reduce-Forward* principle. A semantic switch uses verified evidence to determine what the consumer still needs and which computations and transmissions can still affect acceptance. The residual request and its proof references let the next domain verify the same progress and choose how to proceed.